\documentclass[11pt,a4paper]{article}
\usepackage[utf8]{inputenc}
\usepackage{amsmath,amssymb}
\usepackage[margin=2.5cm]{geometry}

\newcommand{\cE}{\mathcal{E}}
\newcommand{\Hm}{\mathbb{H}_m}
\newcommand{\tc}{\tau_c}
\newcommand{\bra}[1]{\langle #1 |}
\newcommand{\ket}[1]{| #1 \rangle}

\title{
Quantum Mechanics with a non-zero correlation time:\\
Some further considerations}
\author{Jean-Philippe Bouchaud\\[2pt]
\small Capital Fund Management, 23 rue de l'Universit\'e, 75007 Paris, France \\[2 pt] \small Académie des Sciences, Paris \\[2pt]
\small (\texttt{jean-philippe.bouchaud@cfm.com}) \\[2pt]
Jarek Duda \\[2 pt]
\small Institute of Computer Science, Jagiellonian University,
\L{}ojasiewicza 6, 30-348 Krak\'ow, Poland\\[2pt]
\small (\texttt{jaroslaw.duda@uj.edu.pl})}
\date{} 

\begin{document}
\maketitle

\begin{abstract}
We revisited Ref. \cite{orig} and found that a factor of $2$ is missing in a calculation leading to the energy correction due to a finite correlation time $\tc$ of the quantum noise. In fact, we show
that an exact unitary transformation removes the coupling between $x$ and the
$p$-sector in the kinetic term, which allows one to obtain easily the result up
to order $\tc^2$: in the sector $n=0$, the energy levels are those of a particle of mass $m$ in the
effective potential
$V+(\hbar\tc/4m)V''+\tc^2\left[V'^2/2m+(\hbar^2/32m^2)V^{(4)}\right]$.  The first-order term has the form of the
Darwin term of the Dirac theory, with which it coincides for
$\tc=\hbar/2mc^2$. If $\tc$ is instead a universal constant, it increases the
proton radius inferred from electronic hydrogen relative to muonic hydrogen,
with the sign of the former ``proton radius puzzle''; recent hydrogen
spectroscopy then requires $\tc\lesssim3\times10^{-29}$~s. Finally, the result given in \cite{orig} for the harmonic oscillator was given to first order in $\tc$ only; the exact spectrum is now worked out. We also point out
that, contrary to what was suggested in \cite{orig}, real transitions towards
the negative-energy levels of the $p$-sector occur without any additional
coupling as soon as the potential is not quadratic and has a continuum. The
resulting level width is smaller than any power of $\tc$ for smooth
potentials, but scales as $\tc^{1/2}$ for a one-dimensional $\delta$ well and
as $\tc^{3/2}$ for the Coulomb potential: taken at face value, the stability
of hydrogen would then require $\tc\lesssim10^{-40}$~s. 
\end{abstract}

\section{Introduction and summary of the model}
\label{sec:intro}

In the original paper of one of us~\cite{orig}, the white noise that drives Feynman paths
in the standard formulation of quantum mechanics is replaced by an
Ornstein--Uhlenbeck process: the momentum $p=m\,\mathrm{d}x/\mathrm{d}t$ of a
particle of mass $m$ in a one-dimensional potential $V(x)$ has an exponential
correlator, Eq.~(4), with a small correlation time $\tc$. The amplitude
$\Psi(x,q)$ then depends on the position $x$ and on the rescaled momentum $q$,
with $p=\sqrt{m\hbar/\tc}\,q$, and its stationary states obey the following generalized Schrödinger equation
\footnote{see also the discussion in \cite{Duda0}.}
\begin{equation}
E\Psi(x,q) = \frac{\hbar}{2\tc}\left[\nabla_q^2\Psi(x,q) - q^2\Psi(x,q)\right]
+ i\sqrt{\frac{\hbar^3}{m\tc}}\;q\,\nabla_x\Psi(x,q) + V(x)\Psi(x,q).
\tag{7}
\end{equation}
Expanding $\Psi(x,q)=\sum_{n\geq 0}\xi_n(x)\mathcal{H}_n(q)$, Eq.~(8), where
$\mathcal{H}_n$ are the harmonic oscillator eigenstates, leads to
\begin{equation}
E\xi_n = -\frac{\hbar}{\tc}\left(n+\tfrac12\right)\xi_n + V\xi_n
+ i\sqrt{\frac{\hbar^3}{2m\tc}}
\left[\sqrt{n}\,\xi_{n-1}' + \sqrt{n+1}\,\xi_{n+1}'\right].
\tag{9}
\end{equation}
This hierarchy is solved perturbatively in $\tc$ with the ansatz
\begin{equation}
E = \frac{\cE_0}{\tc} + \cE_1 + \tc\,\cE_2 + \dots,
\qquad
\xi_n(x) = \tc^{\,n/2}\left[\phi_{n,0}(x) + \tc\,\phi_{n,1}(x)+\dots\right].
\tag{11,\,12}
\end{equation}
To lowest orders one finds $\cE_0=-\hbar/2$, Eq.~(14),
$\phi_{1,0}=i\sqrt{\hbar/2m}\,\phi_{0,0}'$, Eq.~(17),
$\phi_{2,0}=\tfrac{i}{2}\sqrt{\hbar/m}\,\phi_{1,0}'$, Eq.~(19), and the
standard Schr\"odinger equation $\Hm\phi_{0,0}=\cE_1\phi_{0,0}$, Eq.~(20), with
$\Hm=-(\hbar^2/2m)\nabla_x^2+V(x)$. The first correction $\cE_2$ follows from
the next order of the $n=0$ equation,
\begin{equation}
\cE_1\phi_{0,1}+\cE_2\phi_{0,0} = V\phi_{0,1}
+ i\sqrt{\frac{\hbar^3}{2m}}\,\phi_{1,1}',
\tag{16}
\end{equation}
which requires $\phi_{1,1}$, obtained in turn from the $n=1$ equation at order
$\tc^{1/2}$, Eq.~(18). This last equation contains an error.

The purpose of this note is fourfold: (i) to correct Eq.~(18) and the
equations that follow from it, in Sections~\ref{sec:error}--\ref{sec:checks};
(ii) to correct the exact harmonic oscillator spectrum, Eq.~(26),
in Section~\ref{sec:checks}; (iii) to extend the calculation to order $\tc^2$ and to
all sectors $n$, Section~\ref{sec:secondorder}, and to point out an analogy
with the Darwin term of the Dirac theory, together with the constraint that
hydrogen spectroscopy puts on a universal $\tc$, in Section~\ref{sec:darwin};
(iv) to correct the statement, made at the end of the original paper, that
real transitions towards the $n\geq1$ levels of the $p$-sector require
additional couplings, and to discuss truncations of the ladder that remove
these transitions, Section~\ref{sec:widths}.

Equations (1)--(17), (19), (20) and the discussion of the uncertainty relation,
Eqs.~(27)--(28), are unaffected. Unprefixed equation numbers refer to the
original paper; corrected equations carry a prime, and new equations are
numbered (C1), (C2), \dots

\section{Origin of the error}
\label{sec:error}

Inserting the expansions (11) and (12) into Eq.~(9) for $n=1$, the terms of
order $\tc^{1/2}$ involving $\phi_{1,1}$ are $\cE_0\,\phi_{1,1}$ on the
left-hand side and $-\tfrac{3\hbar}{2}\phi_{1,1}$ on the right-hand side. With
$\cE_0=-\hbar/2$, Eq.~(14), the net coefficient is $-\hbar$ and not
$-\hbar/2$. Equation (18) should therefore read
\begin{equation}
\cE_1 \phi_{1,0} = -\hbar\,\phi_{1,1} + V\phi_{1,0}
+ i\sqrt{\frac{\hbar^3}{2m}}\left(\phi_{0,1}' + \sqrt{2}\,\phi_{2,0}'\right).
\tag{18$'$}
\end{equation}
This is the same gap $\hbar$ between the $n=0$ and $n=1$ levels of the
$p$-sector that leads to Eq.~(17), which is correct as printed.

\section{Corrected equations}
\label{sec:corrected}

Combining Eq.~(18$'$) with Eqs.~(17) and (19) gives, instead of Eq.~(21),
\begin{equation}
\phi_{1,1}' = i\sqrt{\frac{1}{2m\hbar}}\left[(V-\cE_1)\phi_{0,0}'\right]'
+ i\sqrt{\frac{\hbar}{2m}}\,\phi_{0,1}''
- i\sqrt{\frac{\hbar^3}{8m^3}}\,\phi_{0,0}^{(4)},
\tag{21$'$}
\end{equation}
i.e.\ one half of the original right-hand side. Inserting this expression into
Eq.~(16) yields
\begin{equation}
(V-\cE_1)\phi_{0,1} - \frac{\hbar^2}{2m}\phi_{0,1}''
= \cE_2\,\phi_{0,0}
+ \frac{\hbar}{2m}\left[(V-\cE_1)\phi_{0,0}'\right]'
- \frac{\hbar^3}{4m^2}\,\phi_{0,0}^{(4)},
\tag{22$'$}
\end{equation}
and, using Eq.~(20) to eliminate the fourth derivative,
\begin{equation}
\left(\Hm - \cE_1\right)\phi_{0,1}
= \left(\cE_2 - \frac{\hbar}{2m}V''\right)\phi_{0,0}
- \frac{\hbar}{2m}V'\phi_{0,0}'.
\tag{23$'$}
\end{equation}

The operator acting on $\phi_{0,1}$ is thus $\Hm-\cE_1$, with the
\emph{same} mass $m$ as in Eq.~(20), and not $\mathbb{H}_{m/2}-\cE_1$ as stated
in the original paper. Since $\Hm-\cE_1$ annihilates
$\phi_{0,0}=\Phi_\varepsilon$, it cannot be inverted on the full space, and
Eqs.~(24) and (25) must be replaced as follows.

\section{Corrected expression for the energy shift}
\label{sec:shift}

Equation (23$'$) has a solution only if its right-hand side is orthogonal to
$\Phi_\varepsilon$ (the usual solvability condition of perturbation theory).
Projecting Eq.~(23$'$) onto $\Phi_\varepsilon$ and using the hermiticity of
$\Hm$ gives
\begin{equation}
\cE_2 = \frac{\hbar}{2m}\,
\bra{\Phi_\varepsilon}\left(V'' + V'\partial_x\right)\ket{\Phi_\varepsilon},
\qquad \langle\Phi_\varepsilon|\Phi_\varepsilon\rangle = 1 .
\end{equation}
For a bound state, $\Phi_\varepsilon$ can be chosen real and an integration by
parts gives
$\bra{\Phi_\varepsilon}V'\partial_x\ket{\Phi_\varepsilon}
=\tfrac12\int \mathrm{d}x\, V'\,(\Phi_\varepsilon^2)'
=-\tfrac12\langle V''\rangle$. The corrected version of Eq.~(25) is therefore
\begin{equation}
\cE_2\,\tc = \frac{\hbar\tc}{4m}\,
\bra{\Phi_\varepsilon}V''\ket{\Phi_\varepsilon}.
\tag{25$'$}
\end{equation}
In other words, to first order in $\tc$ the energy levels in the $n=0$ sector
are those of a particle of mass $m$ in the effective potential
$V(x) + (\hbar\tc/4m)\,V''(x)$.

The correction to the wave-function, Eq.~(24), becomes
\begin{equation}
\ket{\phi_{0,1}} = \left(\Hm-\cE_1\mathbb{I}\right)^{-1}_{\perp}
\left(\cE_2 - \frac{\hbar}{2m}V'' - \frac{\hbar}{2m}V'\partial_x\right)
\ket{\Phi_\varepsilon} + c\,\ket{\Phi_\varepsilon},
\tag{24$'$}
\end{equation}
where $(\cdot)^{-1}_{\perp}$ denotes the inverse restricted to the subspace
orthogonal to $\Phi_\varepsilon$. The constant $c$ does not affect $\cE_2$; it
is fixed by the normalisation
$\sum_n\int\mathrm{d}x\,|\xi_n(x)|^2=1$, which gives, to first order in $\tc$
and with a real $c$,
$c=-\tfrac12\langle\phi_{1,0}|\phi_{1,0}\rangle
=-(\hbar/4m)\int\mathrm{d}x\,|\Phi_\varepsilon'|^2$.
Hence $\langle\phi_{0,0}|\phi_{0,1}\rangle\neq 0$ in general: the condition
$\langle\phi_{0,0}|\phi_{0,1}\rangle=0$ invoked in the original paper does not
hold and is not what determines $\cE_2$.

\section{Consistency checks and the Pais-Uhlenbeck oscillator}
\label{sec:checks}

\begin{itemize}
\item \emph{Free particle.} For $V'\equiv 0$ the correction vanishes, as stated
in the original paper.
\item \emph{Harmonic oscillator.} For $V(x)=m\omega^2x^2/2$ one has
$V''=m\omega^2$, and Eq.~(25$'$) gives
$\cE_2\tc=\hbar\omega^2\tc/4$ for all oscillator levels $\ell$. This coincides
with the shift $(2n+1)\hbar\omega^2\tc/4$ quoted below Eq.~(26) in \cite{orig} for $n=0$.
\end{itemize}

Equation (26) is in fact correct to first order in $\tc$ only. For
$V(x)=m\omega^2x^2/2$ the model is the Pais--Uhlenbeck
oscillator~\cite{PU}: the action (5) leads to the equation of motion
$\tc^2\,x^{(4)}+\ddot x+\omega^2x=0$, whose characteristic frequencies obey
$\tc^2\Omega^4-\Omega^2+\omega^2=0$, i.e.
\begin{equation}
\Omega_\pm = \frac{\sqrt{1+2\omega\tc}\,\pm\,\sqrt{1-2\omega\tc}}{2\tc}.
\end{equation}
The exact spectrum is then
\begin{equation}
E_{n,\ell} = -\hbar\Omega_+\left(n+\tfrac12\right)
+ \hbar\Omega_-\left(\ell+\tfrac12\right),
\tag{26$'$}
\end{equation}
with
$\Omega_+ = \tc^{-1}\left[1-\tfrac12(\omega\tc)^2+O(\omega\tc)^4\right]$ and
$\Omega_- = \omega\left[1+\tfrac12(\omega\tc)^2+O(\omega\tc)^4\right]$.
The first-order shift $(2n+1)\hbar\omega^2\tc/4$ is unchanged, so the check
above is unaffected. However, the level spacing in $\ell$
is modified at order $\tc^2$, and the problem becomes ill-defined for
$\omega>1/(2\tc)$ rather than for $\omega>1/\tc$.

\section{Extension to order $\tc^2$}
\label{sec:secondorder}

The simplicity of Eq.~(25$'$) has a direct explanation, which also gives the
next order. Let $P=-i\hbar\partial_x$, $\pi=-i\partial_q$ and
$a=(q+\partial_q)/\sqrt{2}$, so that $[q,\pi]=i$ and $[a,a^\dagger]=1$.
Equation~(7) is the eigenvalue problem for
\begin{equation}
H = -\frac{\hbar}{\tc}\left(a^\dagger a+\tfrac12\right)
-\sqrt{\frac{\hbar}{2m\tc}}\,\left(a+a^\dagger\right)P + V(x)
= -\frac{\hbar}{2\tc}\left[\pi^2+\left(q+\alpha P\right)^2\right]
+\frac{P^2}{2m}+V(x),
\end{equation}
with $\alpha:=\sqrt{\tc/m\hbar}$. The unitary operator
$U=\exp\left(i\alpha\,P\,\pi\right)$ leaves $P$ and $\pi$ unchanged and
satisfies $U^\dagger\left(q+\alpha P\right)U=q$ and
$U^\dagger x\,U=x-\lambda\pi$, so that
\begin{equation}
U^\dagger H\,U = -\frac{\hbar}{\tc}\left(a^\dagger a+\tfrac12\right)
+\frac{P^2}{2m} + V\!\left(x-\lambda\pi\right),
\qquad \lambda:=\sqrt{\frac{\hbar\tc}{m}}.
\label{eq:Hexact}
\end{equation}
No approximation has been made at this stage. For $V'\equiv 0$ the two sectors
decouple, which is why the free-particle spectrum is exact to all orders in
$\tc$.  For a general potential, $x$ and the $p$-sector are coupled only through
the displacement $\lambda\pi=O(\tc^{1/2})$ in the argument of $V$.
In terms of the original variables, the coordinate denoted $x$ in
Eq.~\eqref{eq:Hexact}, whose kinetic term is $P^2/2m$, is
$X=x+\tc^2\ddot x$, since the Heisenberg equations of Eq.~(7) give
$\lambda\pi=\tc^2\ddot x$. It obeys $\dot X=P/m$ and $m\ddot X=-V'(x)$, the
latter being the equation of motion derived from the action (5).

Expanding $V(x-\lambda\pi)$ in powers of $\lambda$ and eliminating the
transitions between the levels $n$ of the $p$-sector, which are separated by
gaps $\hbar/\tc$, one obtains an effective Hamiltonian acting on $x$ alone in
each sector $n$. Two types of terms contribute up to order $\tc^2$:
(i) the diagonal part $\langle n|V(x-\lambda\pi)|n\rangle$, with
$\langle n|\pi^2|n\rangle = n+\tfrac12$ and
$\langle n|\pi^4|n\rangle=\tfrac34(2n^2+2n+1)$;
(ii) the second-order contribution of the linear term $-\lambda\pi V'$, which
couples $n$ to $n\pm1$ and gives
$\lambda^2 V'^2\,(\tc/\hbar)\left[\tfrac{n+1}{2}-\tfrac{n}{2}\right]
=\tc^2V'^2/2m$, independently of $n$. All other contributions are
$O(\tc^3)$. The result is
\begin{equation}
H^{(n)}_{\rm eff} = -\frac{\hbar}{\tc}\left(n+\tfrac12\right) + \Hm
+ (2n+1)\,\frac{\hbar\tc}{4m}\,V''
+ \tc^2\left[\frac{V'^2}{2m}
+ (2n^2+2n+1)\,\frac{\hbar^2}{32m^2}\,V^{(4)}\right] + O(\tc^3).
\label{eq:Heff}
\end{equation}
Hence, up to order $\tc^2$, the energy levels are those of a particle of mass
$m$ in a modified, sector-dependent potential.

Writing $E=-\hbar(n+\tfrac12)/\tc+\cE_1+\tc\,\cE_2+\tc^2\cE_3+\dots$ and
treating the $\tc$-dependent terms of Eq.~\eqref{eq:Heff} by standard
perturbation theory around a non-degenerate bound state $\Phi_\varepsilon$ of
$\Hm$, one finds
\begin{equation}
\cE_2 = (2n+1)\,\frac{\hbar}{4m}\,\langle V''\rangle,
\end{equation}
which reduces to Eq.~(25$'$) for $n=0$ and gives the factor $(2n+1)$ for the
other sectors, and
\begin{equation}
\cE_3 = \frac{1}{2m}\,\langle V'^2\rangle
+ (2n^2+2n+1)\,\frac{\hbar^2}{32m^2}\,\langle V^{(4)}\rangle
+ (2n+1)^2\left(\frac{\hbar}{4m}\right)^{2}\sum_{k\neq\varepsilon}
\frac{\left|\bra{\Phi_k}V''\ket{\Phi_\varepsilon}\right|^2}
{\cE_1-\cE_1^{(k)}} ,
\label{eq:E3}
\end{equation}
where $\langle\cdot\rangle$ denotes the average in $\Phi_\varepsilon$, and the
sum runs over the other eigenstates $\Phi_k$ of $\Hm$, with energies
$\cE_1^{(k)}$.

Two exactly soluble cases provide checks of Eq.~\eqref{eq:Heff}.
\begin{itemize}
\item \emph{Linear potential.} For $V(x)=Fx$, Eq.~\eqref{eq:Hexact} can be
diagonalised exactly by completing the square in $\pi$: all levels are shifted
by exactly $\tc^2F^2/2m$, in agreement with Eq.~\eqref{eq:Heff}.
\item \emph{Harmonic oscillator.} For $V(x)=m\omega^2x^2/2$,
Eq.~\eqref{eq:Heff} is a harmonic oscillator of frequency
$\omega\sqrt{1+\omega^2\tc^2}=\omega\left[1+\tfrac12(\omega\tc)^2+\dots\right]$,
shifted by $(2n+1)\hbar\omega^2\tc/4$, with no further constant term at order
$\tc^2$. This agrees with the expansion of the exact spectrum, Eq.~(26$'$).
\end{itemize}
The term in $V^{(4)}$ and the sum in Eq.~\eqref{eq:E3} vanish in both cases and
are therefore not tested by these checks.

The expansion assumes that $V$ is smooth on the scale $\sqrt{\hbar\tc/m}$.
For singular potentials it breaks down beyond first order: for the Coulomb
potential in three dimensions, for instance, $\langle V'^2\rangle$ diverges in
$S$ states, and the correction beyond Eq.~(25$'$) is of order $\tc^{3/2}$.
Moreover, the levels are in general not sharp; see Section~\ref{sec:widths}.

At order $\tc^3$ the reduction no longer takes the form of a potential: the
correction to the energy denominators generates a term proportional to
$V'\,(E-\Hm)\,V'$, which depends on momentum and on the energy.

\section{Analogy with the Darwin term and bound on $\tc$}
\label{sec:darwin}

The results of Section~\ref{sec:secondorder} have a close analogue in the
non-relativistic reduction of the Dirac equation~\cite{FW,BD}. There, the
potential energy $V$ of an electron acquires, to order $1/c^2$, the Darwin
correction
\begin{equation}
H_{\rm D} = \frac{\hbar^2}{8m^2c^2}\,\nabla^2 V .
\end{equation}
Its usual interpretation is that the position of the electron fluctuates over
a distance $\sim\hbar/2mc$ (\emph{Zitterbewegung}), because of virtual
transitions to the negative-energy states, which lie at a distance $2mc^2$;
the electron therefore feels the potential averaged over these fluctuations.

The same mechanism is at work here. In Eq.~\eqref{eq:Hexact} the position
appears as $x-\lambda\pi$, i.e.\ a slow coordinate plus a fluctuation driven by
the $p$-sector, of variance $\sigma^2=\lambda^2\langle\pi^2\rangle
=\hbar\tc/2m$ in the sector $n=0$, i.e.\ $\sigma^2=D\tc$ with $D=\hbar/2m$,
half the mean-square displacement of such a diffusion during $\tc$. The
fluctuation is due to virtual transitions to the level $n=1$, which lies at a
distance $\Delta=\hbar/\tc$ below the level $n=0$. In three dimensions the
transformation leading to Eq.~\eqref{eq:Hexact} applies component by
component, and the first-order term of Eq.~\eqref{eq:Heff} becomes
$(\hbar\tc/4m)\nabla^2V$. This is the Darwin term with the correspondence
\begin{equation}
\tc \;\longleftrightarrow\; \frac{\hbar}{2mc^2},
\qquad\text{i.e.}\qquad
\Delta=\frac{\hbar}{\tc} \;\longleftrightarrow\; 2mc^2 .
\label{eq:dictionary}
\end{equation}
In both cases $\sigma^2=\hbar^2/2m\Delta$, and the first-order correction is
$\tfrac12\sigma^2\nabla^2V$. The correspondence does not extend term by term to the next order in the Foldy--Wouthuysen expansion \cite{FW}. For an electrostatic potential, the
spin-independent terms of order $1/c^4$ are, in one dimension and in the
standard representation~\cite{Pachucki,FW8},
\begin{equation*}
\frac{P^6}{16m^5c^4}+\frac{\hbar^2V'^2}{8m^3c^4}
+\frac{5}{128m^4c^4}\left[P^2,\left[P^2,V\right]\right]
-\frac{3\hbar^2}{64m^4c^4}\left\{P^2,V''\right\}.
\end{equation*}
Using $[P^2,[P^2,V]]=\hbar^4V^{(4)}-4\hbar^2PV''P$ and
$\{P^2,V''\}=2PV''P-\hbar^2V^{(4)}$, the last two terms are equal to
$(11\hbar^4/128m^4c^4)\,V^{(4)}-(\hbar^2/4m^4c^4)\,PV''P$. The term in $V'^2$ does coincide with $\tc^2V'^2/2m$ under the
correspondence~\eqref{eq:dictionary}, but the term in $V^{(4)}$ is $11$ times
larger than in Eq.~\eqref{eq:Heff} for $n=0$, which gives
$\hbar^4V^{(4)}/128m^4c^4$, and the kinetic corrections and the term
$PV''P$, which expresses the decrease of the \emph{Zitterbewegung} amplitude
with momentum, have no counterpart here, where the kinetic energy $P^2/2m$ is
exact. There is no
analogue of the spin--orbit term either.

Two readings of this correspondence must be distinguished.
\begin{itemize}
\item \emph{A mass-dependent $\tc$.} For the electron,
$\hbar/2mc^2\approx6.4\times10^{-22}$~s is the inverse of the
\emph{Zitterbewegung} angular frequency. With $\tc=\hbar/2mc^2$, Eq.~(4) gives
$\langle v(s)v(u)\rangle=c^2\exp(-2mc^2|s-u|/\hbar)$ for the velocity $v=p/m$,
which is the velocity correlator of the Kac telegraph process (speed $c$,
reversal rate $mc^2/\hbar$) whose analytic continuation gives the Dirac
equation in $1+1$ dimensions~\cite{GJKS}. In real time, the velocity
fluctuates around $P/m$ with root-mean-square value
$\sqrt{\hbar/2m\tc}=c$ and angular frequency $1/\tc=2mc^2/\hbar$, and the
position with root-mean-square amplitude $\hbar/2mc$. Under the same
correspondence, the condition $\omega<1/(2\tc)$ of Section~\ref{sec:checks} reads
$\hbar\omega<mc^2$. In this reading the present model is an effective
description of a known relativistic effect: its first-order term is the Darwin
term itself and must not be added to it. For the full ladder of the $p$-sector, this is a matching of scales, not a
derivation of the Dirac theory; the correspondence becomes exact, in $1+1$
dimensions, only when the ladder is truncated to its first two levels
(see the end of Section~\ref{sec:widths}).

\item \emph{A universal $\tc$.} If instead $\tc$ is a universal constant, whose
effects add to the known relativistic corrections, the first-order term has
the form of the finite-nuclear-size correction
$\tfrac16\langle r^2\rangle\nabla^2V$. For two particles with the same $\tc$,
the transformation of Section~\ref{sec:secondorder} applies to each of them,
and the relative coordinate is smeared with variance $\hbar\tc/2\mu$ per axis,
where $\mu$ is the reduced mass. The squared proton charge radius inferred
from the $S$ levels of a hydrogen-like atom is then increased by
\begin{equation}
\delta r_p^2=\frac{3\hbar\tc}{2\mu},
\label{eq:dr2}
\end{equation}
which is about $186$ times larger in electronic than in muonic hydrogen.

A universal $\tc$ therefore makes the radius extracted from electronic
hydrogen larger than the muonic one. This is the sign of the ``proton radius
puzzle'' of 2010: the values available by 2013, $0.8775(51)$~fm from electronic
data~\cite{CODATA2010} and $0.84087(39)$~fm from muonic
hydrogen~\cite{Pohl,Antognini}, would correspond to
$\tc\approx3.6\times10^{-28}$~s. Subsequent hydrogen measurements have
largely removed the discrepancy, and now constrain the model instead. The
most precise one, $r_p=0.8406(15)$~fm from the $2S$--$6P$
transition~\cite{Maisenbacher}, differs from the muonic value by
$-0.0005(26)$~fm$^2$ in $r_p^2$, which gives
\begin{equation}
\tc\lesssim2.8\times10^{-29}~\mathrm{s},
\qquad\text{i.e.}\qquad \frac{\hbar}{\tc}\gtrsim24~\mathrm{TeV}
\label{eq:bound}
\end{equation}
(95\% credible upper limit, for a Gaussian likelihood and a flat prior on
$\tc\geq0$); with the same treatment, the earlier Lamb-shift value
$0.833(10)$~fm~\cite{Bezginov} gives $1.5\times10^{-28}$~s.
The hydrogen determinations are, however, not all mutually consistent: the
$1S$--$3S$ and $2S$--$8D$ transitions give $0.8482(38)$~fm~\cite{Grinin} and
$0.8584(51)$~fm~\cite{Brandt}, which taken alone would correspond to
$\tc\approx0.7(4)\times10^{-28}$~s and $1.7(5)\times10^{-28}$~s, above the
bound~\eqref{eq:bound}. Since a universal $\tc$ shifts all the electronic
determinations by the same amount, it cannot account for this scatter. Its
signature would be the same offset,
$\tfrac32\hbar\tc\,(1/m_e-1/m_\mu)$, between the electronic and muonic squared
radii of every nucleus, together with a shift of the levels of muonium, which
the systems discussed below could test.
The bound~\eqref{eq:bound} is an order-of-magnitude estimate: it uses a non-relativistic model at
distances far below the Compton wavelength of the electron, and it relies on
the most precise of the available hydrogen measurements; see
also~\cite{Duda}. It does not depend on whether the proton itself is smeared:
its contribution to Eq.~\eqref{eq:dr2}, $3\hbar\tc/2m_p$, is the same in the
two atoms and cancels in the comparison. More importantly, the estimate only
accounts for the shift of the levels and not for their width, which leads to
a much more severe constraint; see Section~\ref{sec:widths}.

Other hydrogen-like systems can be compared through the shift of the
$1S$--$2S$ interval,
\begin{equation}
\delta\nu_{1S-2S}=-\frac{7}{12}\,Z^4\left(\frac{\mu}{m_e}\right)^{3}
\frac{E_h}{h}\,\frac{\delta\langle r^2\rangle}{a_0^2},
\qquad \delta\langle r^2\rangle=\frac{3\hbar\tc}{2\mu},
\label{eq:nu}
\end{equation}
where $Z$ is the nuclear charge, $m_e$ the electron mass, $a_0$ the Bohr
radius and $E_h=\hbar^2/m_ea_0^2$ the Hartree energy. Per fm$^2$ of
$\delta\langle r^2\rangle$, the interval decreases by $1.37$~MHz in hydrogen,
$1.35$~MHz in muonium, $0.17$~MHz in positronium and $21.9$~MHz in He$^+$.
Muonium has no nuclear structure: its measured $1S$--$2S$ interval, known to
$9.8$~MHz~\cite{Meyer}, only gives $\tc\lesssim7\times10^{-26}$~s. The
accuracy of $10$~kHz aimed at by the Mu-MASS experiment~\cite{MuMASS} would
correspond to $\tc\sim7\times10^{-29}$~s, provided the muon mass, which
enters through $\mu$, is known independently with a matching accuracy, which
is not yet the case. The $1S$--$2S$ interval of He$^+$, not yet measured, is
$16$ times more sensitive than that of hydrogen, but the comparison would be
limited by the $\alpha$-particle radius from muonic
helium~\cite{Krauth}, $1.67824(83)$~fm, i.e.\ $0.0028$~fm$^2$ in
$r_\alpha^2$: this corresponds to $\tc\sim3\times10^{-29}$~s, comparable to
the bound~\eqref{eq:bound}.

\end{itemize}

Finally, a term of the Darwin form, with a coefficient set by the time step
and by the discretisation rule, appears in a lattice random-walk
model~\cite{Faber}, and a positive (Euclidean) phase-space walk with a
velocity gap $\Delta$ gives a first-order shift
$-(\hbar^2/4m\Delta)\langle V''\rangle$~\cite{Duda}, which for
$\Delta=\hbar/\tc$ has the magnitude of Eq.~(25$'$) and the opposite sign.

\section{Real transitions and level widths}
\label{sec:widths}

The expansion of Section~\ref{sec:secondorder} gives real energies at every
order in $\tc$. For a general potential, however, the levels also acquire a
width. Writing $y:=\lambda\pi$ and $p_y:=-\hbar q/\lambda$, so that
$[y,p_y]=i\hbar$, Eq.~\eqref{eq:Hexact} reads, exactly,
\begin{equation}
U^\dagger H\,U = \frac{P^2}{2m}
-\left[\frac{p_y^2}{2m}+\frac{m\,y^2}{2\tc^2}\right] + V(x-y).
\label{eq:twobody}
\end{equation}
The particle thus interacts, through $V$, with a fictitious partner of
negative energy held in a harmonic trap of frequency $1/\tc$. The partner can
go down $N$ levels and release the energy $N\hbar/\tc$ if the particle can
absorb it. Two conditions must be met.
\begin{itemize}
\item \emph{A coupling that cannot be removed.} If $V$ is linear or
quadratic, the coupling in Eq.~\eqref{eq:twobody} is eliminated exactly, by a
shift of $q$ or by a transformation to normal modes, and no transition
occurs. This is why these two cases are exactly soluble.
\item \emph{Final states at the released energy.} A continuum always provides
them. For a confining potential the spectrum of $\Hm$ is discrete and the
levels remain sharp, apart from the mixing of accidentally close levels of
different sectors.
\end{itemize}

When both conditions are met, the widths can be computed to lowest order in
the coupling (golden rule, plane-wave final states of wavevector $k$). For a
bound state $\Phi_\varepsilon$ whose extent is much larger than $\lambda$, in
a potential centred at the origin with Fourier transform $\widetilde V(k)$,
the amplitude to reach the level $N$ of the $p$-sector from the level $0$ is
$\widetilde V(k)\,\Phi_\varepsilon(0)\,\langle N|e^{-ik\lambda\pi}|0\rangle$,
with $|\langle N|e^{-ik\lambda\pi}|0\rangle|^2=e^{-\mu}\mu^N/N!$ and
$\mu=\lambda^2k^2/2$. Energy conservation, $\hbar^2k^2/2m\simeq N\hbar/\tc$,
imposes $\mu=N$.

\emph{One-dimensional $\delta$ well.} For $V(x)=-g\,\delta(x)$, with
$\kappa=mg/\hbar^2$, $E_b=-\hbar^2\kappa^2/2m$ and $\kappa\lambda\ll1$, the
partial width for the emission of the particle with kinetic energy
$N\hbar/\tc$ is
\begin{equation}
\Gamma_N = 2\sqrt{\frac{2}{N}}\;\frac{N^Ne^{-N}}{N!}\;|E_b|\,\kappa\lambda,
\qquad \kappa\lambda=\sqrt{\frac{2|E_b|\tc}{\hbar}},
\label{eq:GammaDelta}
\end{equation}
i.e.\ $\Gamma_N/(|E_b|\kappa\lambda)=1.04$, $0.54$, $0.37$ for $N=1,2,3$,
and $\simeq2/(\sqrt{\pi}N)$ for large $N$. The width is of order $\tc^{1/2}$,
as is the shift of the level due to the smearing of the potential,
$(4/\sqrt{\pi})\,|E_b|\,\kappa\lambda$: no expansion in powers of $\tc$
exists in this case. The sum over $N$ diverges logarithmically for a strict
$\delta$ function; a finite range $b\ll\lambda$ cuts it off at
$N\sim\lambda^2/b^2$, so that
$\Gamma\simeq(4/\sqrt{\pi})\,|E_b|\,\kappa\lambda\,\ln(\lambda/b)$ to
logarithmic accuracy.

\emph{Coulomb potential.} For $V(r)=-e^2/r$ in three dimensions, with a fixed
centre, $\widetilde V(k)=-4\pi e^2/k^2$, $|\Phi_{1S}(0)|^2=1/\pi a_0^3$, and
$N$ the total number of quanta of the three components of the $p$-sector, the
same calculation gives
\begin{equation}
\Gamma_{1S}\simeq4\sqrt{2}\;S\;E_h\left(\frac{\tc}{t_a}\right)^{3/2}
\approx3.5\,E_h\left(\frac{\tc}{t_a}\right)^{3/2},
\qquad S:=\sum_{N\geq1}\frac{N^{N-3/2}e^{-N}}{N!}\approx0.62,
\label{eq:GammaH}
\end{equation}
where $E_h=\hbar^2/ma_0^2$ is the Hartree energy and
$t_a=\hbar/E_h\approx2.4\times10^{-17}$~s. The width of the $\nu S$ level is
smaller by a factor $\nu^3$. For $\tc$ at the bound~\eqref{eq:bound}, the
lifetime $\hbar/\Gamma_{1S}$ of the ground state would be a few seconds.
Taken at face value, the stability of hydrogen over $10^{10}$ years would
require $\tc\lesssim10^{-40}$~s. In the mass-dependent reading of
Section~\ref{sec:darwin}, $\tc=\hbar/2mc^2$, the lifetime would be
$\sim5\times10^{-11}$~s: these transitions are the analogue of the transitions
to negative-energy states, which the filled Dirac sea forbids in the Dirac
theory. Nothing
forbids them {\it a priori} here, unless some new physical mechanism counters the
Ostrogradsky instability. These numbers are indicative only:
they are lowest-order estimates, and the particle is emitted with a kinetic
energy $N\hbar/\tc$ at which a non-relativistic description does not apply.

\emph{Smooth potentials.} If $V$ is analytic and varies on a scale
$b\gg\lambda$, the Fourier components of $V$ and of $\Phi_\varepsilon$ at the
wavevectors $k\simeq\sqrt{2N}/\lambda$ required by energy conservation are
exponentially small. The widths are then smaller than any power of $\tc$, and
the expansion of Section~\ref{sec:secondorder}, which is presumably only
asymptotic, is not affected at any finite order.

It was stated at the end of the original paper that real transitions towards
the $n\geq1$ levels of the $p$-sector would require additional terms in the
Hamiltonian coupling $x$ and $p$, or a coupling to another field. The above
shows that Eq.~(7) itself induces such transitions as soon as $V$ is not
quadratic and has a continuum. This is the quantum counterpart of the
Ostrogradsky instability mentioned above~\cite{Woodard}, which the exactly soluble harmonic
oscillator does not reveal. Indeed, the expansion of $V(x-\lambda\pi)$ in Eq.~\eqref{eq:Hexact} generates
couplings of precisely this type, e.g.\ $6g\lambda^2x^2\pi^2$ for $V=gx^4$.
The level number of the $p$-sector is conserved only when $V'\equiv0$, as a
consequence of translation invariance, or when $V$ is linear or quadratic.  The low-energy physics is therefore blind to the
$p$-sector only for sufficiently smooth potentials, and then only up to
exponentially small terms.

Whether a consistent completion exists is an open question. One possibility
is to quantise the $p$-sector with positive energies, using an indefinite
metric as in Lee--Wick theories~\cite{LW}; the violation of causality that this entails on the
time scale $\tc$ is not unnatural in a model that is non-local in time on
that scale. Alternatively, if the action (5) is the truncation of a non-local action,
it has been argued that only solutions that are analytic in $\tc$ should be
retained~\cite{EW,Simon}, which is what the ansatz (11,\,12) does; the widths
computed above would then be artefacts of the truncation.

Another possibility is that the ladder itself is truncated to $n=0,\dots,Q$, as for a parafermionic mode
of order $Q$~\cite{Green}, whose algebra is that of a spin $J=Q/2$. With
$a^\dagger a\to J_z+Q/2$ and $a+a^\dagger\to2J_x/\sqrt{Q}$, Eq.~(7) becomes
\begin{equation}
H_Q=-\frac{\hbar}{\tc}\left(J_z+\frac{Q+1}{2}\right)
-\frac{2c^\star}{\sqrt{Q}}\,J_x\,P+V(x),
\qquad c^\star:=\sqrt{\frac{\hbar}{2m\tc}},
\label{eq:HQ}
\end{equation}
which amounts to replacing the Ornstein--Uhlenbeck noise by the sum of $Q$
independent two-valued noises $\pm c^\star/\sqrt{Q}$, with the same
correlator (4). For $V=0$ the spectrum is
\begin{equation}
E_n(P)=-\frac{(Q+1)\hbar}{2\tc}
+\left(1-\frac{2n}{Q}\right)\sqrt{m^2C^4+C^2P^2},
\qquad C:=\sqrt{Q}\,c^\star,\quad n=0,\dots,Q.
\label{eq:EQ}
\end{equation}
The branch $n=0$ is that of a relativistic particle of mass $m$ and limiting
velocity $C$. To first order in $\tc$, its effective Hamiltonian is
$\Hm+(\hbar\tc/4m)V''-\tc P^4/(4Q\hbar m^2)$: the term of Eq.~(25$'$) does not
depend on $Q$, and the full ladder, with its exact kinetic energy, is
recovered for $Q\to\infty$. For $Q=1$, Eq.~\eqref{eq:HQ} is the Dirac
Hamiltonian in $1+1$ dimensions with $mc^{\star 2}=\hbar/2\tc$, and the noise is
the Kac telegraph process~\cite{GJKS}: the branch $n=1$ has a negative
kinetic energy, weakly bound states lie in a gap $\hbar/\tc$ and are sharp,
and the lower branch can be filled as in the Dirac theory. For $Q=2$ the
branch $n=1$ is a flat band at $-3\hbar/2\tc$ and the gap $\hbar/\tc$
remains. For $Q\geq3$ the branch $n=1$ has a positive kinetic energy and
reaches the bottom of the branch $n=0$ at a finite momentum, so that real
transitions reappear. Only $Q=1$ and $Q=2$ are therefore protected.

\section*{Acknowledgements}
We used Claude to check the results and derive the
$O(\tau_c^2)$ correction and the level widths.

\end{document}